\documentclass[11pt,a4paper]{article}
\usepackage[utf8]{inputenc}
\usepackage[T1]{fontenc}
\usepackage{lmodern}
\usepackage{amsmath,amssymb}
\usepackage[margin=2.2cm]{geometry}
\usepackage{fancyhdr}

\begin{document}

% ==================== PAGE 1 (Original p. 1677) ====================
\begin{flushright}
\small\textbf{YADERNAYA FIZIKA}\\
\textbf{JOURNAL OF NUCLEAR PHYSICS}\\
\textnormal{Vol. 51, Issue 6, 1990}
\end{flushright}

\vspace{0.2cm}
\noindent{\small \copyright\ 1990}

\begin{center}
\textbf{A. A. PIVOVAROV}\\[0.35cm]
{\large\textbf{ESTIMATE OF THE LIGHT QUARK CONSTITUENT MASS\\
BY THE SUM-RULES METHOD}}\\[0.3cm]
{\small\textbf{\textit{INSTITUTE FOR NUCLEAR RESEARCH, USSR ACADEMY OF SCIENCES}}}\\[0.15cm]
{\footnotesize\textit{(Submitted December 19, 1989)}}
\end{center}

\vspace{0.25cm}
\begin{quote}
\small
On the basis of the operator expansion and the sum-rules method, an estimate of the constituent mass of the light quark $m_u^{\mathrm{const}} = 300 \pm 50\ \mathrm{MeV}$ is obtained.
\end{quote}
\vspace{0.2cm}

1. It is well known that to describe processes with large momentum transfers within the framework of QCD, one can use with good accuracy the approximation of massless light ($u$, $d$, and even $s$) quarks. At the same time, to calculate the parameters of bound states of light quarks (such as resonance masses, decay widths, etc.), a nonrelativistic potential model with one potential or another is successfully applied [1]. The Hamiltonian of potential models includes a parameter associated with the quark that plays the role of an effective---constituent---mass. Numerically, this parameter is approximately equal to one-third of the proton mass. The emergence of the constituent quark mass is related to its strong interaction with gluon fields, which makes it possible to describe (approximately) the quark propagator as the propagator of a free fermion with an effective mass differing from the initial Lagrangian, or current, mass. Such a description is valid only in a certain region of quark energies.

In the present work, we propose a definition of the constituent quark mass as the mass parameter of a free fermion propagator that interpolates a two-quark locally gauge-invariant Green's function of a special form in a certain region of variation of its argument. By using the operator expansion for this Green's function at short distances and comparing this expansion with the free propagator of a fermion of mass $m$, an estimate for the constituent quark mass $m = 300 \pm 50\ \mathrm{MeV}$ is obtained. This quantity is determined mainly by the numerical value of the quark condensate and the mixed quark-gluon condensate of dimension 5 (in units of mass). The sum-rules analysis was carried out in configuration space. The choice of a gauge-invariant Green's function as the quark propagator taking into account its interaction with gluon fields leads to the gauge independence of the constituent mass.

2. As the propagator of the effective quark, we choose a Green's function of the following form:
\begin{equation}
G(x,y) = i N_c^{-1} \left\langle 0 \left| T \psi^a(x) P \exp\left(ig \int_y^x A^\mu(\xi)\, d\xi_\mu\right)^{ab} \bar{\psi}^b(y) \right| 0 \right\rangle,
\end{equation}
where $\psi^a$ is the field of a light quark with zero Lagrangian mass (for example, the $u$-quark), $a$ is the index of the fundamental representation of the color group, $P$ denotes path ordering along the integration contour, which we choose as a straight line connecting the points $x$ and $y$, and $N_c$ is the number of colors. Let us construct the operator expansion for the function (1). By virtue of the gauge invariance of the quantity (1), we fix the gauge in the most convenient form, namely: we choose the gauge $x^\mu A_\mu(x) = 0$ (we have already set $y$ equal to zero). In the chosen gauge, the func-

\vfill
\begin{flushright}
\small\textbf{\textit{1677}}
\end{flushright}

\newpage

% ==================== PAGE 2 (Original p. 1678) ====================
\noindent tion (1) takes the form
\begin{equation}
G(x) = i N_c^{-1} \langle 0 | T \psi^a(x) \bar{\psi}^a(0) | 0 \rangle.
\end{equation}

In what follows, we will be interested only in that part of the function (2) which is proportional to the unit matrix in Lorentz indices; therefore, denoting $\operatorname{tr} G(x) = 4 F(x^2)$, we obtain for $F(x^2)$ the representation
\begin{equation}
F(x^2) = -i N_c^{-1} \cdot 4^{-1} \langle 0 | T \bar{\psi}(0) \psi(x) | 0 \rangle,
\end{equation}
which serves as our starting point for calculating the operator expansion. In the leading order of perturbation theory for the coefficient functions, it is convenient to write this expansion in configuration space. The first term is given simply by the quark condensate and has the form
\begin{equation}
F^{(1)}(x^2) = -(i/4N_c) \langle \bar{\psi}\psi \rangle.
\end{equation}

The next term of the expansion is determined by expanding the quark field $\psi(x)$ in the neighborhood of the point $x=0$:
\[
\psi(x) = \psi(0) + x^\mu D_\mu \psi(0) + \tfrac{1}{2} x^\mu x^\nu D_\mu D_\nu \psi(0) + \dots,
\]
which is valid in our chosen gauge; here $D_\mu = \partial_\mu - ig A_\mu$ is the covariant derivative. After extracting the Lorentz singlet and using the equations of motion, we obtain for the second term of the expansion the expression
\begin{equation}
F^{(2)}(x^2) = -\frac{i}{4N_c} \frac{x^2}{16} \langle g \bar{\psi} \sigma^{\mu\nu} F_{\mu\nu} \psi \rangle.
\end{equation}
Here $\sigma_{\mu\nu} = (i/2)[\gamma_\mu, \gamma_\nu]$, and $F_{\mu\nu}$ is the gluon field-strength tensor.

Computing the expansion of the quark field $\psi(x)$ in $x$ up to the fourth power of $x$ inclusive, using the equations of motion, and isolating the Lorentz scalars, we obtain the expression for the contribution of dimension-7 operators in the form
\begin{equation}
F^{(3)}(x^2) = -\frac{i}{4N_c} \frac{x^4}{24 \cdot 4!} \left\langle \bar{\psi} \left( \frac{3}{4} g^2 (\sigma F)^2 + \frac{3}{2} F^2 - 2i g^2 J_\mu \vec{D}_\mu \right) \psi \right\rangle,
\end{equation}
where $J_\mu = \sum_{q=u,d,s} \bar{q} \gamma_\mu t^a q t^a$, and $t^a$ are the generators of the fundamental representation of the color group, normalized by the condition $\operatorname{tr} t^a t^b = \delta^{ab}/2$.

To estimate the matrix element in formula (6), we use the factorization hypothesis [2], after which we finally obtain
\begin{equation}
F^{(3)}(x^2) = -\frac{i}{4N_c} \frac{x^4}{24 \cdot 48} \langle \bar{\psi}\psi \rangle \langle g^2 F^2 \rangle.
\end{equation}

The mixed quark-gluon condensate can be parameterized as follows:
\begin{equation}
\langle g \bar{\psi} \sigma F \psi \rangle = m_0^2 \langle \bar{\psi}\psi \rangle,
\end{equation}
where $m_0^2 = 0.8 \pm 0.2\ \mathrm{GeV}^2$ [3, 4].

Collecting together relations (4)--(8), we obtain the operator expansion for the Green's function (3) in the form
\begin{equation}
F(x^2) = -\frac{i}{4N_c} \langle \bar{\psi}\psi \rangle \left( 1 + \frac{x^2 m_0^2}{16} + \frac{x^4 \langle g^2 F^2 \rangle}{1152} + \dots \right),
\end{equation}
where the ellipsis denotes higher-order contributions in the dimensions of operators having a nonzero vacuum expectation value.

The Green's function (3), in a certain region of variation of the argument $x^2$ to be specified below, is approximated by the propagator of a free fermion with mass $m$---this parameter plays the role of the constituent quark mass. We denote such a Green's function by $F^{\mathrm{ap}}(x^2)$, namely,
\begin{equation}
F^{\mathrm{ap}}(x^2) = Z m D(x, m),
\end{equation}

\vfill
\begin{flushleft}
\small\textbf{\textit{1678}}
\end{flushleft}

\newpage

% ==================== PAGE 3 (Original p. 1679) ====================
\noindent the constant $Z$ is introduced for the proper normalization of the constituent quark wave function, and the function $D(x, m)$ is the causal function of a scalar boson of mass $m$. The resulting sum rule finally has the following form (moreover, it is convenient to write it in Euclidean configuration space [5]; the Wick rotation is performed by means of the substitution $x^2 \to -x_E^2$, and the subscript $E$ will be omitted in what follows):
\begin{equation}
Z \frac{m K_1(mx) mx}{4\pi^2 x^2} = \frac{a^3}{12} \left( 1 - \frac{x^2 m_0^2}{16} + \frac{x^4 \langle g^2 F^2 \rangle}{1152} + \dots \right).
\end{equation}
In this expression, the explicit form of the function $D(x, m)$ in Euclidean space has been used:
\[
D(x, m) = m x K_1(mx) / 4\pi^2 x^2,
\]
where $K_1(z)$ is the Macdonald function of the first kind, and the notation $|\langle \bar{\psi}\psi \rangle| = a^3$ has been introduced.

3. Formula (11) allows us to estimate the values of the parameters $Z$ and $m$ by comparing the behavior of its left-hand and right-hand sides in the region of admissible $x^2$. One way to estimate these parameters is to use the method of least squares. Let us introduce the notation
\begin{equation}
g(x, m) = m K_1(mx) mx / 4\pi^2 x^2,
\end{equation}
\[
f(x) = \frac{a^3}{12} \left( 1 - \frac{x^2 m_0^2}{16} + x^4 \frac{\langle g^2 F^2 \rangle}{1152} \right),
\]
then the parameters $Z$ and $m$ are determined by minimizing the integral
\begin{equation}
\Delta(Z, m) = \int_{\Delta x} (Z g(x, m) - f(x))^2\, dx,
\end{equation}
where $\Delta x$ denotes the admissible interval of variation of $x$.

The right boundary of the interval (from the side of large $x$) is determined by the requirement of convergence of the expansion on the right-hand side of relation (11), whereas for fixing the left boundary of the interval there is no definite requirement. One possible criterion is the condition $mx \gtrsim 1$, since at this value of the argument of the function $K_1(mx)$, the exponential falloff caused by the presence of mass becomes noticeable. Thus, introducing the criterion for determining the left boundary of the interval in the form $mx \gtrsim 1$, we obtain, after processing relation (11) in accordance with formula (13),
\begin{equation}
m = 300 \pm 50\ \mathrm{MeV}.
\end{equation}

Here, the interval is $\Delta x = 3.3\text{--}4.2\ \mathrm{GeV}^{-1}$, and the quantity $Z = 1.4$. The numerical values are given for the parameter values $a = 0.24\ \mathrm{GeV}$ and $\langle g^2 F^2 \rangle = 0.48\ \mathrm{GeV}^4$. By varying the values of the condensates $a$, $\langle g^2 F^2 \rangle$, and $m_0^2$, one can obtain the constituent quark mass as a function of these parameters. The quoted error in (14) reflects only the uncertainties of the method and does not reflect errors in the determination of the vacuum condensates. The numerical value (14) is fairly stable against changes in the interval boundaries whenever a solution to the minimization problem exists, since additional requirements are imposed on it. One of these requirements is that the functions on the right- and left-hand sides of relation (11) agree to within an accuracy no worse than 10\%. Further refinement of the result (14) can be achieved by calculating corrections to the coefficient functions of the operator expansion (9) and taking into account the next-in-dimension terms of this expansion, although for operators of dimension 9 it is quite difficult to estimate the numerical value accurately without resorting to any additional simplifying hypotheses.

4. In conclusion, we emphasize that this paper formulates a clear definition of the concept of the constituent quark mass used in potential models to describe bound states of light quarks, and provides a method for calculating it using QCD sum rules. The obtained

\vfill
\begin{flushright}
\small\textbf{\textit{1679}}
\end{flushright}

\newpage

% ==================== PAGE 4 (Original p. 1680) ====================
\noindent value is in agreement with previously used estimates. Our method makes it easy to include the Lagrangian mass of the quark in the consideration and to find the dependence of the constituent mass on the Lagrangian mass. Thus, it is possible to explicitly calculate the dependence of a very important parameter of potential models---the constituent quark mass---on the fundamental parameters of QCD, such as the vacuum condensates of quark and gluon fields and the Lagrangian quark masses. Within the framework of our method, one can easily see how exactly the constituent quark mass turns into the Lagrangian mass for heavy quarks.

The author is grateful to K. G. Chetyrkin for his interest in the work and useful remarks.

\vspace{0.4cm}
\begin{center}
\textbf{References}
\end{center}
\vspace{0.1cm}

\begin{enumerate}
\small
\setlength{\itemsep}{0.15em}
\item de Rujula A. et al. // Phys. Rev. 1975. V. D12. P. 147. Greenberg O. W. // Ann. Rev. of Nucl. and Part. Phys. 1978. V. 28. P. 327. Dalitz R. H. // Nucl. Phys. 1981. V. A353. P. 251.
\item Shifman M. A. et al. // Nucl. Phys. 1979. V. B147. P. 385; 447.
\item Belyaev V. M., Ioffe B. L. // Zh. Eksp. Teor. Fiz. (Sov. Phys. JETP). 1982. Vol. 83. P. 876.
\item Ovchinnikov A. A., Pivovarov A. A. // Yad. Fiz. (Sov. J. Nucl. Phys.). 1988. Vol. 48. P. 1135.
\item Pivovarov A. A., Tokarev V. F. // Yad. Fiz. (Sov. J. Nucl. Phys.). 1985. Vol. 41. P. 524.
\end{enumerate}

\vspace{0.8cm}
\begin{center}
\small\textbf{PIVOVAROV A. A.}\\[0.2cm]
\textbf{ESTIMATE OF THE LIGHT QUARK CONSTITUENT MASS\\
BY THE SUM-RULES METHOD}
\end{center}

\begin{quote}
\small
The operator expansion and the sum-rules method are applied to estimate the constituent mass of the light quark. The obtained result is $m_u^{\mathrm{const}} = 300 \pm 50\ \mathrm{MeV}$.
\end{quote}

\vfill
\begin{flushleft}
\small\textbf{\textit{1680}}
\end{flushleft}

\end{document}